\documentclass{article}

\usepackage{amssymb,amsfonts,amsmath,stmaryrd}
\usepackage{cite,enumerate,float,indentfirst}
\usepackage{color}
\usepackage{yfonts}
\usepackage{url}
\usepackage{graphicx}

\def\be{\begin{eqnarray}}
\def\ee{\end{eqnarray}}
\def\nn{\nonumber}

\def\Tr{{\rm Tr}\,}

\def\A{{\cal A}}
\def\w{\hbox{\textgoth{w}}}
\def\S{\chi}

\newcommand{\beq}{\begin{equation}}
\newcommand{\eeq}{\end{equation}}
\newcommand{\beqa}{\begin{eqnarray}}
\newcommand{\eeqa}{\end{eqnarray}}

\definecolor{red}{rgb}{1,0,0}
\definecolor{orange}{rgb}{1,0.5,0}
\definecolor{violet}{rgb}{0.7,0,1}

\voffset= - 1.1in
\hoffset= - 1.0in         

\begin{document}

\title{\vspace{1.5cm}\bf
Evidence for Vogel's universality in two-dimensional Yang–Mills theory
}

\author{
M. Chepurnoi$^{b,c,d,}$\footnote{chepurnoi.ma22@physics.msu.ru},
A. Mironov$^{c,d,e,}$\footnote{mironov@lpi.ru,mironov@itep.ru},
A. Morozov$^{a,c,e,}$\footnote{morozov@itep.ru},
M. Sharov$^{b,c,f,}$\footnote{
sharov.mr22@physics.msu.ru
}
}

\date{ }

\maketitle

\vspace{-6cm}

\begin{center}
\hfill MIPT/TH-32/26\\
\hfill FIAN/TD-21/26\\
\hfill ITEP/TH-42/26\\
\hfill IITP/TH-35/26
\end{center}

\vspace{3cm}

\begin{center}
$^a$ {\small {\it MIPT, Dolgoprudny, 141701, Russia}}\\
$^b$ {\small {\it Institute for Theoretical and Mathematical Physics, MSU, 119991 Moscow, Russia}}\\
$^c$ {\small {\it NRC ``Kurchatov Institute", 123182, Moscow, Russia}}\\
$^d$ {\small {\it Lebedev Physical Institute, Moscow 119991, Russia}}\\
$^e$ {\small {\it Institute for Information Transmission Problems, Moscow 127994, Russia}}\\
$^f$ {\small {\it Institute for Nuclear Research, Moscow 117312, Russia}}
\end{center}

\vspace{.1cm}

\begin{abstract}
There is an old observation that the first term in the large $N$ expansion of Wilson loops in two-dimensional
Yang-Mills theory (which is, in essence, a unitary matrix model)
is universal: that is, similar behaviour is observed for different gauge groups.  However, the precise meaning of this observation has remained obscure.
We suggest and provide substantial evidence that this universality is actually {\it Vogel’s universality}: the first few terms of the large $N$ expansion of Wilson averages in the defining and adjoint representations
depend on the group solely through Vogel's parameters. This suggests that these Wilson averages and, perhaps, even the
partition function of two-dimensional Yang-Mills theory itself, exhibit the Vogel's universality.
If this is the case, it should hardly come as a surprise, given that two-dimensional Yang-Mills theory is closely related to Chern-Simons theory, for which the Vogel’s universality has already been established.
\end{abstract}

\bigskip

\newcommand\smallpar[1]{
  \noindent $\bullet$ \textbf{#1}
}

\section{Introduction}

Three decades ago, P. Vogel discovered a universality \cite{Vogel95,Vogel99}
(see also the recent reviews in \cite{KMS,MS}).
This universality claims that Wilson averages in Chern-Simons theory with gauge group $G$ and in the adjoint sector (i.e. in adjoint representation and its descendants) are rational symmetric functions of three projective parameters $\alpha$, $\beta$, $\gamma$, and the choice of any simple Lie group $G$ (or of the Lie supergroup $\mathfrak{osp}(1|2n)$) is associated with an isolated point at three lines in the Vogel's projective plane $(\alpha,\beta,\gamma)$. The universality was manifestly demonstrated for: the Chern-Simons partition function \cite{MkrtVes12,Mkrt13,KreflMkrt,M2}, for the dimensions \cite{Vogel99} and quantum dimensions \cite{Westbury03,MkrtQDims} of the adjoint representation, eigenvalues of the second and higher Casimir operators \cite{LandMan06,MkrtSergVes,ManeIsaevKrivMkrt, IsaevProv, IsaevKriv,IsaevKrivProv} in these representations, the volume of simple Lie groups \cite{KhM}, the HOMFLY-PT knot/link polynomial colored with adjoint representation \cite{MMMuniv,MMuniv,BM4} and the Racah matrix involving the adjoint representation and its descendants \cite{MMuniv,ManeIsaevKrivMkrt, IsaevProv, IsaevKriv,IsaevKrivProv} (see also \cite{KLS}). All these quantities are this or that way related to Wilson averages (knot invariants). The fact that the universality is a property of Chern-Simons theory rather representation theory is not that much surprising since P. Vogel originally obtained his universality from knot theory. This point becomes especially transparent after the Macdonald deformation, i.e. after coming to the refined Chern-Simons theory \cite{BM,B,BMM,MM}.

The Vogel's parameters for simple Lie algebras are listed in Table \ref{vogelparm}. Since one can scale all of these parameters at once with an arbitrary constant we choose $\alpha=-2$ so that the sum $\alpha+\beta+\gamma$ is equal to the dual Coxeter number $h^\vee$.
\begin{table}[!ht]
\centering
\begin{tabular}{|c|c|c|c|c|c|}
\hline
gauge group & $\alpha$ & $\beta$ & $\gamma$ & $h^\vee=\alpha+\beta+\gamma$ \\
\hline
$SU(N)$ & $-2$ & $2$ & $N$ & $N$ \\
$SO(2N+1)$ & $-2$ & $4$ & $2N-3$ & $2N-1$ \\
$Sp(2N)$ & $-2$ & $1$ & $N+2$ & $N+1$ \\
$SO(2N)$ & $-2$ & $4$ & $2N-4$ & $2N-2$ \\
$G_2$ & $-2$ & $\frac{10}{3}$ & $\frac{8}{3}$ & $4$ \\
$F_4$ & $-2$ & $5$ & $6$ & $9$ \\
$E_6$ & $-2$ & $6$ & $8$ & $12$ \\
$E_7$ & $-2$ & $8$ & $12$ & $18$ \\
$E_8$ & $-2$ & $12$ & $20$ & $30$ \\
$\mathfrak{osp}(1|2N)$&-2&4&-2N-3&-2N-1\\
\hline
\end{tabular}
\caption{Vogel's parameters are given in the minimal normalization of the corresponding root system, i.e. such that the long roots has the length square 2.}
\label{vogelparm}
\end{table}

Note that the Vogel's universality is rather associated not with representation theory of algebras but with Chern-Simons/knot theory: all the universal quantities are this or that way related to Wilson averages in this theory (knot invariants).

The real origin for the universality to emerge in Chern-Simons theory remains unclear, neither clear is where one has to look for more examples of it (if any). One of evident ideas is to test the universality in other gauge theories. The simplest one is the two-dimensional Yang-Mills theory \cite{Mig1,Mig2,Rus}, which is a topological theory similarly to Chern-Simons theory, and, moreover, has direct relations with this latter \cite{Vafa}\footnote{In fact, \cite{Vafa} even considers equivalence of the $q$-deformed two-dimensional Yang-Mills theory and Chern-Simons theory, and, in \cite{GRRY}, there is discussion of their relation to the Schur and Macdonald indices.}. In the present letter, we test this idea and check if the two-dimensional Yang-Mills theory is universal in the Vogel's sense.

In fact, some preliminary results already appeared in literature: in \cite{CNS}, the authors studied the Wilson averages in the large $\gamma$ limit and noted a kind of universality, but assigned it to {\it another} universality, of a string emerging from the gauge theory: that one and the same string theory is produced from Yang-Mills theories with distinct gauge groups.

Since manifest expressions even for the simplest Wilson averages are not available in the closed form, we  consider only the large $\gamma$ expansion of Wilson averages, and check the universality of coefficients in this expansion with computer simulations. We managed to check that the first coefficients of expansion demonstrate a universal behaviour in the sense that they are simple polynomials of $\beta$, though, in this way, we can not check if they are symmetric in $\beta$ and $\gamma$. Thus the possible universality is only supported, but not proved in this letter.  Here we explain only the results, leaving numerous  technical details for a separate publication \cite{ChSh}.

We begin with reminding the origins of the central formula (\ref{Wlg}) for Wilson averages in $2d$ Yang-Mills theory for $SU(N)$ gauge group. Then we claim that the result of evaluation of the sum (\ref{Wlg}) in the case of the defining and adjoint representations can be rewritten in terms of $\alpha,\beta,\gamma$-parameters for all other simple groups, at least in the large $\gamma$ approximation. This is our main message.

\section{Two-dimensional Yang-Mills theory in a nutshell}

The $2d$ Yang-Mills theory with the gauge group $SU(N)$ on the lattice is given by the Wilson action
\be
S_W={N\over 2\alpha A_p} \sum_p\Tr\Big(U_p+U_p^\dag\Big)
\ee
where the sum runs over the plaquettes $p$; $\alpha$ is a coupling constant, $A_p$ is the area of the plaquette, and $U_p = \prod_i V_i$ is a unitary matrix associated with the plaquette $p$, consisting of $l_p$ edges to which the unitary matrices $V_i$ ($i=1, \ldots, l_p$) are assigned.

The partition function of this theory on the disc with the boundary $C$ is given by the integral
\be
Z(U_C;A_p,N,\alpha)=\int \prod_pdU_p e^{S_W}
\ee
where the integral runs over all links but those constituting the boundary $C$.

Now we will use the formula
\be
\exp\left({N\over 2\alpha A_p} \sum\Tr\Big(U_p+U_p^\dag\Big)\right)=\sum_Rc_R\left({N\over \alpha A_p}\right)D_R\S_R[U_p]
\ee
where $c_R$ are some coefficients, the sum runs over all Young diagrams, $\S_R[U]$ are characters of the representation $R$ of $SU(N)$ associated with the Young diagram $R$, which are the Schur polynomials, and $D_R$ is the dimension of this representation, $D_R=\S_R[{\bf 1}]$. This formula is correct since the both parts of the identity are invariant quantities, and the Schur functions form a complete polynomial basis.

One can check \cite{DZ} that, at small $A_p$, i.e. in the continuum limit\footnote{Or, equivalently, at small $\alpha$, i.e. at the weak coupling limit.}, the coefficients are\footnote{The general elegant exact formula for these coefficients can be found in \cite[Eq.(A.30)]{DZ}, see also it in a more general context in \cite[Eqs.(3.30)-(3.31)]{GKMU} and in \cite{MMZU}.}
\be
c_R\left({N\over \alpha A_p}\right)\sim 1-\alpha A_p{C_2(R)\over 2N}+O\left({A_p^2}\right)=\exp\left(-\alpha A_p{C_2(R)\over 2N}+O\left({A_p^2}\right)\right)\longrightarrow \exp\left(-\alpha A_p{C_2(R)\over 2N}\right)
\ee
Using this formula, one obtains the contribution of one plaquette into the partition function:
\be\label{1p}
\int dU \sum_RD_R\S_R[U_p]\exp\left(-\alpha A_p{C_2(R)\over 2N}\right)
\ee
Although this formula is derived in the limit of small $\alpha A_p$, we shall subsequently use it for the entire range of $\alpha A_p$ values, that is, as a definition that replaces the Wilson action.

Now consider the two neighbour plaquettes. They contribute to the partition function is
\be \label{top}
\int dV\sum_{R_1,R_2}D_{R_1}D_{R_2}\S_{R_1}[U_1V]\S_{R_2}[U_2V^\dag]\exp\left(-\alpha A_1{C_2(R_1)\over 2N}-\alpha A_2{C_2(R_2)\over 2N}\Big)\right)=\nn\\
=\sum_RD_R\S_R[U_1U_2]\exp\left(-\alpha (A_1+A_2){C_2(R)\over 2N}\right)
\ee
where $V$ is the common link of the two plaquettes, and we used the orthogonality property \cite{Mac}
\be\label{orth}
\int dV\S_{R_1}[U_1V]\S_{R_2}[U_2V^\dag]={\S_{R_1}[U_1U_2]\over D_{R_1}}\delta_{R_1,R_2}
\ee

From now on, we will use the notation
\be\label{A}
{\cal A}:=\alpha A
\ee
and call it area, thereby choosing a unit of measurement for area.
Comparing (\ref{1p}) and (\ref{top}), one may conclude that integrating over common link of two plaquettes just removes it, and the whole answer for the partition function is
\be
Z(U_C;\A_C,N)=\sum_RD_R\S_R[U_C]\exp\left(-\A_C{C_2(R)\over 2N}\right)
\ee
where $U_C$ is the monodromy, the matrix associated with the boundary (which is not integrated over), and $\A_C$ is the area inside the boundary.

Now let us consider the Wilson average on the sphere with representation $R$ running along the Wilson line, i.e. we have the curve $C$ that divides the sphere into two parts of areas $\A_1$ and $\A_2$, and one also inserts the Wilson line operator $\Tr_R P\exp\left(\oint_C dx^\mu \hbox{\textgoth{A}}_\mu(x)\right)=\Tr_R U_C$ associated with loop $C$, where $\hbox{\textgoth{A}}_\mu(x)$ is the gauge field:
\be \label{Wl}
W_R(C):=\left<\Tr_R U_C\right>=\int dU_C Z(U_C;\A_1,N)Z(U_C^\dag;\A_2,N)\Tr_R U_C=\nn\\
=\sum_{R_1,R_2}{\cal N}^{R_2}_{R_1R}D_{R_1}D_{R_2}\exp\left(-{\A_1C_2(R_1)+\A_2C_2(R_2)\over 2N}\right)
\ee
where
\be\label{LR}
{\cal N}^{R_2}_{R_1R}=\int dU \S_{R_1}[U]\S_{R_2}[U^\dag]\S_{R}[U]
\ee
are structure constants of the group $SU(N)$, which can be defined as\footnote{Note that these structure constants generally differs from the Littlewood-Richardson coefficients, and essentially depend on $N$. 
For instance, in the $SU(3)$ case, we have ${\cal N}^{[1]}_{[2][1,1]}=1$, whereas the corresponding Littlewood–Richardson coefficient is zero. For the sake of simplicity, we do not explicitly indicate this dependence on $N$.}
\be \label{p1}
\S_{R_1}[U]\S_{R_2}[U]=\sum_R{\cal N}^{R}_{R_1R_2}\S_R[U]
\ee
where the sum runs over all Young diagrams.
These coefficients celebrate the property\footnote{This follows from the orthogonality condition (\ref{orth}) at $U_1=U_2={\bf 1}$.}
\be\label{p2}
{\cal N}^{R_1}_{R_2R}={\cal N}^{R_2}_{R_1\bar R}
\ee
where $\bar R$ denotes the conjugate representation, its character being $\S_{\bar R}[U]=\S_R[U^+]$.

In the case of the Riemann surface of genus $g$, one similarly obtains \cite{Rus}
\be \label{Wlg}
W_R(C)=\sum_{R_1,R_2}{\cal N}^{R_2}_{R_1R}D_{R_1}D_{R_2}^{1-2g}\exp\left(-{\A_1C_2(R_1)+\A_2C_2(R_2)\over 2N}\right)
\ee
In particular, if one puts $R=\emptyset$, the r.h.s. of this formula is just the partition function:
\be \label{pf}
{\cal Z}(\A,N)=\sum_{R}D_{R}^{2-2g}\exp\left(-{\A C_2(R)\over 2N}\right)
\ee

\section{Evaluating partition function and Wilson loops analytically}

There are some analytic results at large $N$ in the leading order, which we review in this section. From now on, we consider only the genus zero case, which is our main interest in this letter.

\subsection{Partition function}

Thus, the partition function is given by the formula
\be
{\cal Z}(A,N,\alpha)=\sum_R D_R^2\exp\left(-{\cal A}{C_2(R)\over 2N}\right)=
{\cal Z}(\A,N)
\ee
In fact, the normalization can be chosen arbitrarily: there is no any canonical way to normalize the partition function.
Hence, we rewrite the partition function in the form
\be\label{Zk}
{\cal Z}(\A,N)=\sum_{k_i} \prod_{i\ne j}\left({k_i-k_j\over i-j}\right)
\exp\left(-{{\cal A}\over 2N} \sum_ik_i^2\right)\sim \sum_{k_i} \prod_{i\ne j}\left(k_i-k_j\right)
\exp\left(-{{\cal A}\over 2N} \sum_ik_i^2\right)
\ee
where $k_i:=R_i-i+{N+1\over 2}$, i.e. numbers $k_i$'s are ordered\footnote{The spectrum is not bounded from below, since we deal with $U(N)$, and not with $SU(N)$.}
\be\label{res}
k_1>k_2>\ldots >k_N
\ee
The sum (\ref{Zk}) can be easily extended to unordered $k_i$'s since the summand is symmetric function of $k_i$'s. However, since it is non-symmetric function of $R_i$'s, it cause some subtleties while taking the continuum limit.

\subsection{Two phases in the theory}

The expression (\ref{Zk}) is nothing but a discrete version of the eigenvalue Gaussian integral.
Hence, at the large $N$ limit, it can be evaluated using the standard matrix model technique \cite{DK,Bu,DaK,GM}: the infinite sum (\ref{Zk}) is evaluated at the saddle point. In particular, the density of eigenvalues $\rho(x)$ in this model is given in this limit as in any Gaussian model by the Wigner's semi-circle distribution, which is, in this case, of the form
\be\label{rho}
\left\{
\begin{array}{rcll}
\rho(x)&=&{1\over\pi} \sqrt{{\cal A}-{{\cal A}^2x^2\over 4}}\ \ \ \ \ \ \ \ \ \ &|x|\le{2\over\sqrt{A}}\cr\cr
\rho(x)&=&0&|x|>{2\over\sqrt{A}}
\end{array}\right.
\ee
However, there is a subtlety: in the model (\ref{Zk}), $\rho(x)$ describes the distribution of $R_i$, the line lengths in the Young diagram, hence, one has to take into account the restriction (\ref{res}). It results into an additional requirement \cite{DK} that
\be
\rho(x)\le 1
\ee
for any $x$. For the density (\ref{rho}), it is equivalent to the condition ${\cal A}\le\pi^2$, and one has to expect also another, distinct density function at the values of $\A>\pi^2$. Indeed, as explained in \cite{DK}, a third order phase transition occurs at the point ${\cal A}_c=\pi^2$ between\footnote{The terms appeal to the convention (\ref{A}) so that large values of the coupling constant $\alpha$ correspond to large values of $\A$, and vice versa.} the weak coupling phase (\ref{rho}) and the strong coupling phase at $\A>\pi^2$, and the density function at the strong coupling phase is described by significantly more involved elliptic formulas \cite{DK}.

\subsection{Wilson loops}

It is natural to change the normalization of the Wilson average in (\ref{Wl}) to
\be \label{Wlg2}
W_R(\A_1,\A_2)={1\over D_R {\cal Z}(\A_1+\A_2,N)}
\sum_{R_1,R_2}{\cal N}^{R_2}_{R_1R}D_{R_1}D_{R_2}\exp\left(-{\A_1C_2(R_1)+\A_2C_2(R_2)\over 2N}\right)
\ee
Indeed, at $\A_2=0$, the sum (\ref{Wlg}) becomes
\be
\sum_{R_1,R_2}{\cal N}^{R_2}_{R_1R}D_{R_1}D_{R_2}\exp\left(-{\A_1C_2(R_1)\over 2N}\right)\stackrel{(\ref{p1})}{=}
\sum_{R_1}D_RD_{R_1}^2\exp\left(-{\A_1C_2(R_1)\over 2N}\right)=D_R{\cal Z}(\A_1,N)
\ee
and, at $\A_1=0$, it becomes
\be
\sum_{R_1,R_2}{\cal N}^{R_2}_{R_1R}D_{R_1}D_{R_2}\exp\left(-{\A_2C_2(R_2)\over 2N}\right)\stackrel{(\ref{p2})}{=}
\sum_{R_1,R_2}{\cal N}^{R_1}_{R_2\bar R}D_{R_1}D_{R_2}\exp\left(-{\A_2C_2(R_2)\over 2N}\right)\stackrel{(\ref{p1})}{=}\nn\\
=\sum_{R_2}D_RD_{R_2}^2\exp\left(-{\A_2C_2(R_2)\over 2N}\right)=D_R{\cal Z}(\A_2,N)
\ee
where we used that $D_R=D_{\bar R}$. Hence, for (\ref{Wlg2}), one obtains
\be
W_R(\A_1,0)=W_R(0,\A_2)=1
\ee

Evaluating the infinite sum (\ref{Wlg2}) can be done using the density $\rho(m)$ in the leading order at large $N$, i.e. again at the saddle point: in the both phases, it determines the corresponding Wilson averages. For instance, in the defining representation, the Wilson loops are
\be\label{Wlgw}
W_f^w({\cal A}_1,{\cal A}_2)\ \stackrel{N\to\infty}{=}\
\xi J_1\Big(2\xi^{-1}\Big),\ \ \ \ \ \ \ \xi:=\sqrt{{\cal A}_1^{-1}+{\cal A}_2^{-1}}
\ee
at the weak coupling phase \cite{DK} ($J_1$ is the Bessel function), and are
\be \label{Wlgs}
W_f^s({\cal A}_1,{\cal A}_2)\ \stackrel{{N\to\infty}\atop{{\cal A}_1\to\infty}}{=}\ e^{-{1\over 2}{\cal A}_2}+
\Big(-1-{\cal A}_2+{1\over 2}{\cal A}_2^2\Big)e^{-{\cal A}_2-{1\over 2}{\cal A}_1}+O\Big(e^{-{\cal A}_1}\Big)+\Big({\cal A}_1\leftrightarrow{\cal A}_2\Big)
\ee
at the strong coupling phase \cite{Bu,CNS}.

In the next section, we will be interested in the Wilson averages in the adjoint representation. These Wilson averages in the leading order at large $N$ are certainly just the squares of those in the defining representation \cite{ChSh}:
\be\label{Adjf}
W_{Adj}^{w,s}({\cal A}_1,{\cal A}_2)\ \stackrel{N\to\infty}{=}\ \Big|W_f^{w,s}({\cal A}_1,{\cal A}_2)\Big|^2
\ee
This relation is certainly correct in the both phases, however, it breaks down in the non-leading orders. A similar relation in Chern-Simons theory says that the special knot polynomials $P^L$ of link $L$ (i.e. the Wilson average in the limit $N\to\infty$) enjoy the relation
\be\label{sp}
P_{Adj}^L=\Big(P^L_f\Big)^2
\ee

\section{2d Yang-Mills for other groups}

Formula (\ref{Wlg2}) is generally valid for all groups $G$ for which all representations are completely reducible, i.e. for all simple Lie groups \cite{CS}. We are also interested in the Lie supergroup $\mathfrak{osp}(1|2n)$ from the Vogel's list, which also possesses this property. In invariant terms, this formula is
\be \label{Wlg3}
W_R^G(C)={1\over D_R {\cal Z}(\A_1+\A_2,N)}
\sum_{R_1,R_2}{\cal N}^{R_2}_{R_1R}D_{R_1}D_{R_2}\exp\left(-{\A_1\langle R_1|R_1+2\rho\rangle+\A_2\langle R_2|R_2+2\rho\rangle\over 2h^\vee}\right)
\ee
where the sum runs over all dominant weights $R_i$'s (and $D_R$ denotes the dimension of the representation given by the dominant weight $R$), ${\cal N}^{R_2}_{R_1R}$ is defined by formula (\ref{LR}) for the corresponding characters,
$\rho$ is the Weyl vector\footnote{The weight and root vectors are embedded into a Euclidean space $\mathbb{R}^n$ with the scalar product of vectors $\vec x$ and $\vec y$ denoted as $(x|y)$.}, and $h^\vee=\alpha+\beta+\gamma$ is the dual Coxeter number, while the partition function is
\be
{\cal Z}_G(\A,N)=\sum_R D_R^2\exp\left(-{\cal A}{\langle R|R+2\rho\rangle\over 2h^\vee}\right)
\ee
We looked for the Wilson averages (\ref{Wlg3}) in the defining (minimal fundamental in the case of exceptional groups) and adjoint representations at large $\gamma$ in the form of the $h^\vee$ expansion:
\be\label{ge}
W_{R}^G(C)=\sum_{i=0}\w_{R,i}^G(\A_1,\A_2)\cdot (h^\vee)^{-i}
\ee
and used computer simulations in order to evaluate first few functions $\w^G_{R,i}(\A_1,\A_2)$.

\section{Vogel universality}

The results of computer simulations are as follows:
\begin{itemize}
\item The functions $\w^G_{Adj,0}(\A_1,\A_2)=\eta_{0,0}(\A_1,\A_2)$ are {\it universal}, i.e. the same for all simple Lie groups and for the Lie supergroup $\mathfrak{osp}(1|2n)$, and are given by formulas (\ref{Adjf}) with (\ref{Wlgw}) and (\ref{Wlgs}). This result was earlier observed in \cite{CNS} analytically, and was interpreted there as a phenomenon of one and the same string theory for Yang-Mills theories with distinct gauge groups. Here we propose a phenomenon of the Vogel's universality instead.
\item The functions $\w^G_{Adj,i}(\A_1,\A_2)$ with $i=1,2,3$ can be presented in the form
\be\label{l}
\w^G_{Adj,i}(\A_1,\A_2)=\sum_{j=0}^i\eta_{i,j}(\A_1,\A_2)\cdot \beta^j
\ee
where all functions $\eta_{i,j}(\A_1,\A_2)$ are also universal: they also do not depend on the group.
\item The functions $\w^G_{f,i}(\A_1,\A_2)$ in the defining representation show up a similar universal behaviour for all $i$ though the relation $\w^G_{Adj,0}(\A_1,\A_2)=\w^G_{f,0}(\A_1,\A_2)^2$ is not correct for $i\ne 0$.
\end{itemize}

\bigskip

We confirmed these claims for $\w^G_{Adj,i}(\A_1,\A_2)$ and $\w^G_{f,i}(\A_1,\A_2)$ at $i=0,1,2,3$ in both the weak and strong phases for the classical and exceptional groups, and for the supergroup $\mathfrak{osp}(1|2n)$. However, there is a subtlety: the anzatz (\ref{ge}) is nice at the strong phase, since one can choose large values of $A_{1,2}$ suppressing possible exponential instanton corrections. However, at the weak phase, these corrections can make an impact on the result if one chooses the values of $A_{1,2}$ sufficiently close to the critical point $\pi^2$, since the exponential corrections in this case take the form $e^{-\gamma/ A}$
\cite{CNS2,ChSh}. Hence, one has to choose small enough values of $A_{1,2}$ for the computer simulations, and they perfectly confirm the above claims in this case.

Note that there is a problem that hinders significant improvement in these results because
in the Vogel's table (Table 1) there are only three distinct values of parameter $\beta$ for infinite series, which makes working with polynomials of $\beta$ of higher degrees difficult.

\begin{figure}[h!]
\centering\leavevmode
\includegraphics[width=8 cm]{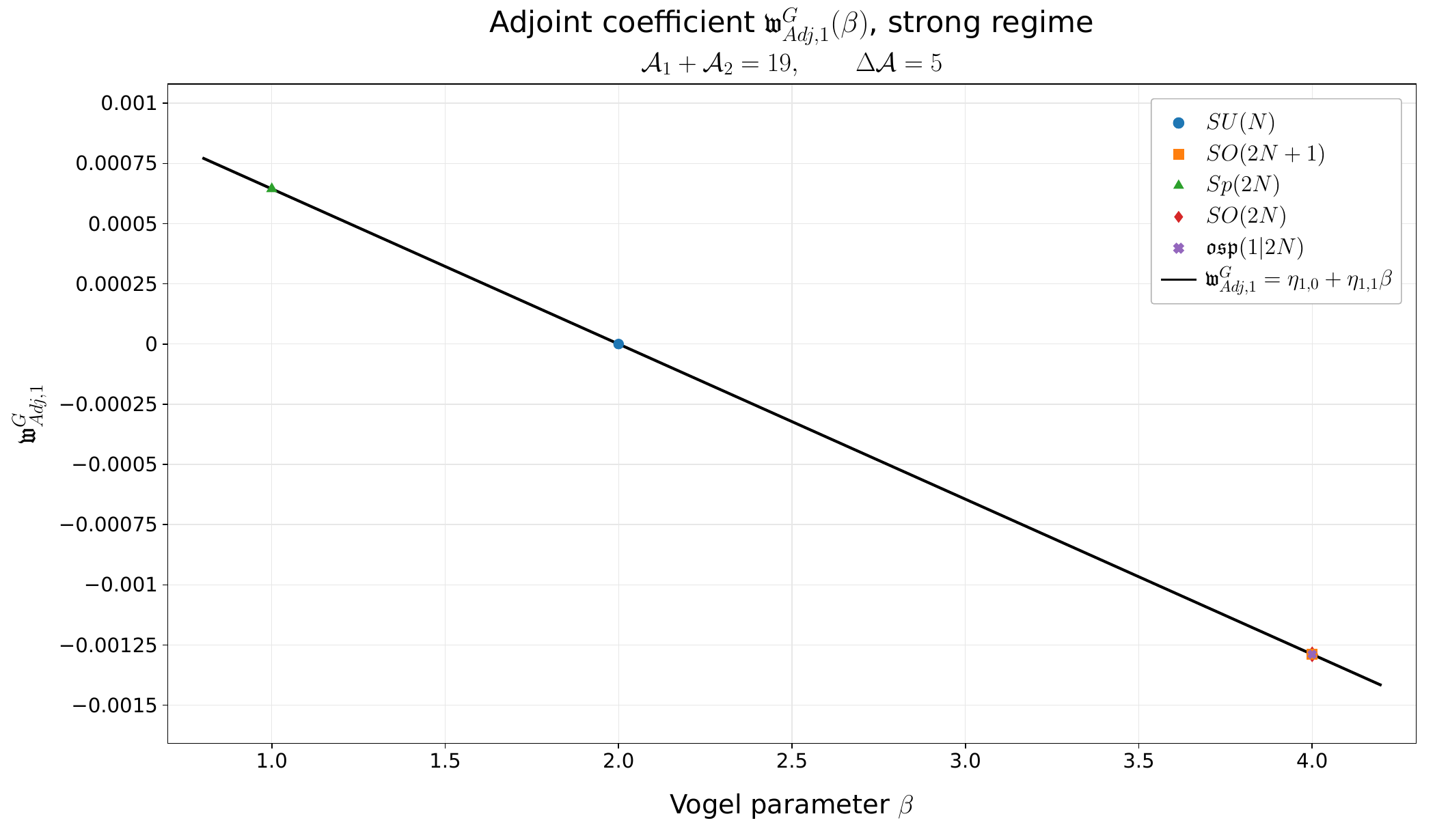}\ \ \ \ \ \includegraphics[width=8 cm]{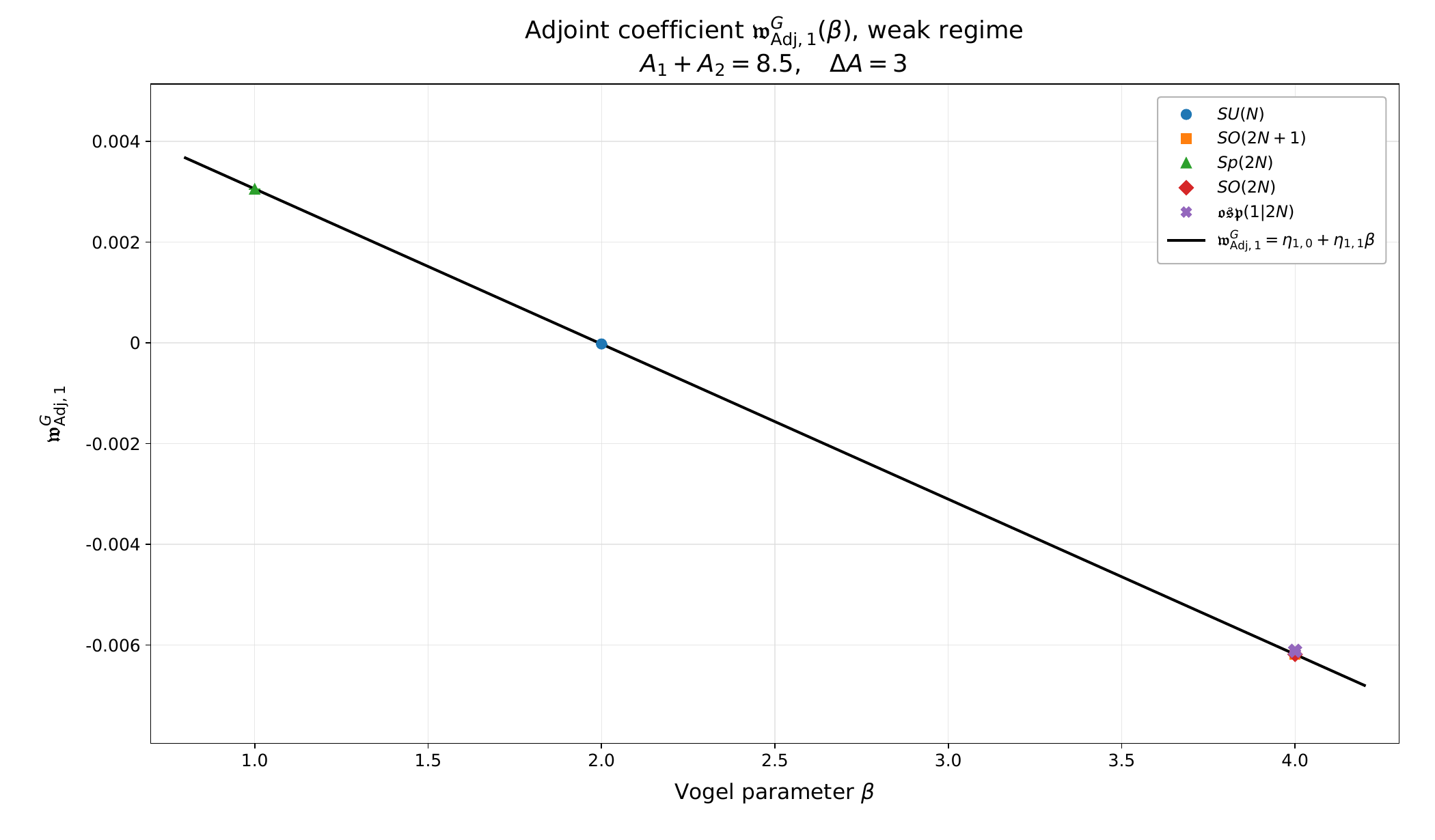}
\caption{$\w^G_{Adj,1}(\A_1,\A_2)$ in the adjoin representation as functions of the Vogel's parameter $\beta$ in the strong and weak regimes. $\Delta \A:=|\A_1-\A_2|$.}
\label{example}
\end{figure}

\begin{figure}[h!]
\centering\leavevmode
\includegraphics[width=8 cm]{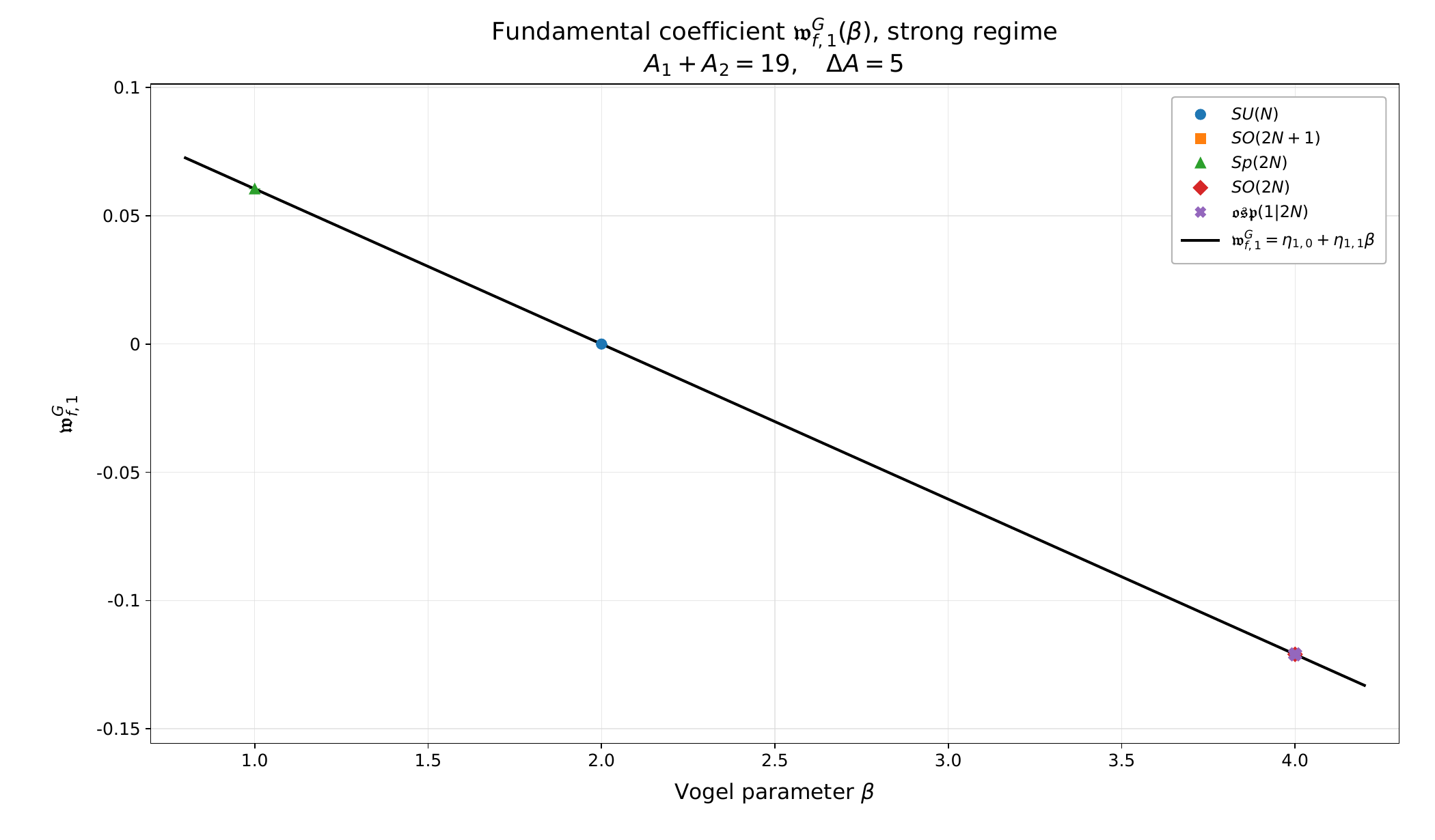}\ \ \ \ \ \includegraphics[width=8 cm]{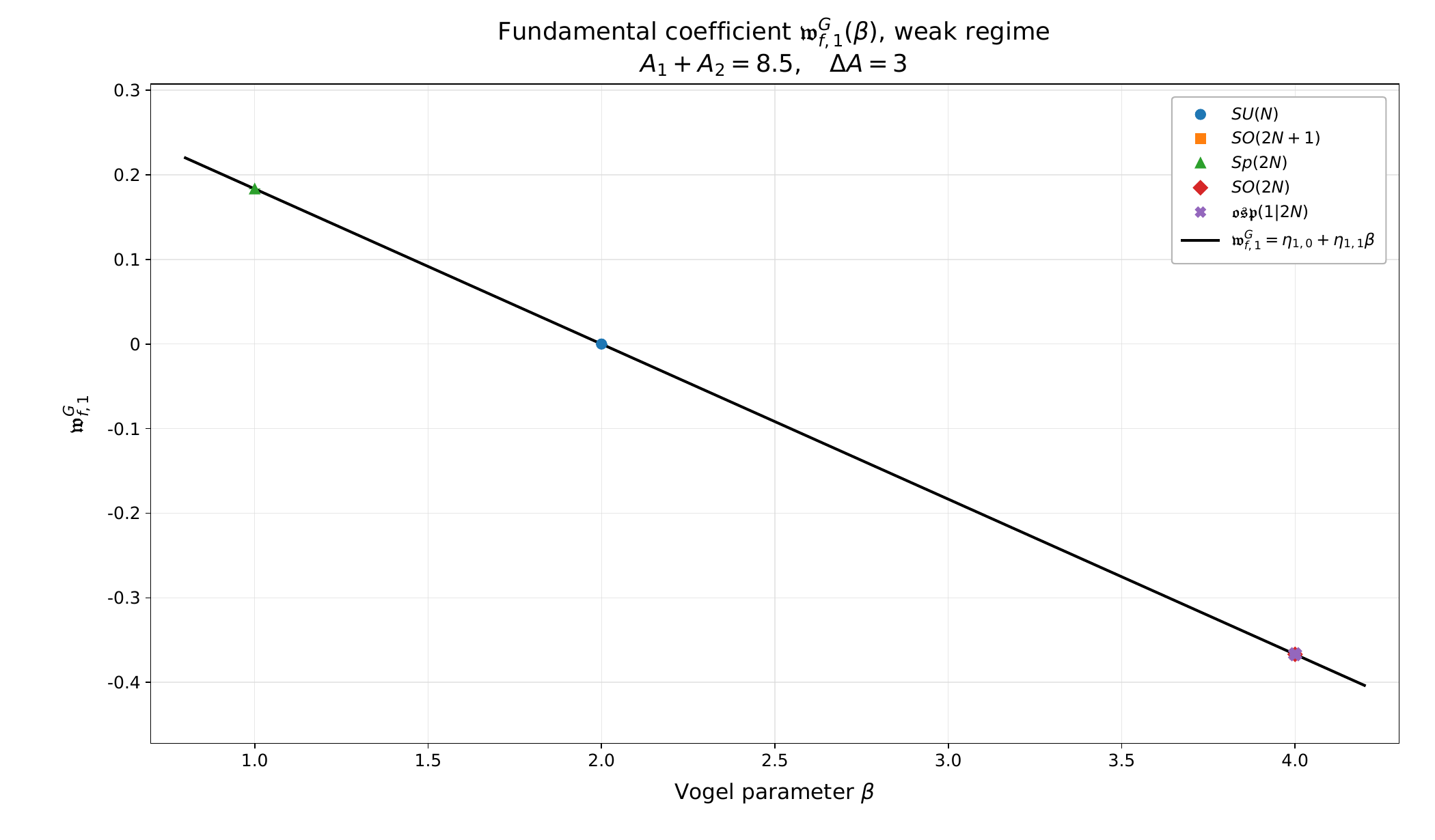}
\caption{$\w^G_{f,1}(\A_1,\A_2)$  in the defining representation as functions of the Vogel's parameter $\beta$ in the strong and weak regimes. $\Delta \A:=|\A_1-\A_2|$.}
\label{example}
\end{figure}

We illustrate the simplest example of $\w^G_{R,1}(\A_1,\A_2)$ for both the fundamental and adjoint representations in Figs.1-2 at paricular values of $\A_1$ and $\A_2$. Similar clear straight lines can be seen for any other values of $\A_1$ and $\A_2$. Many detailed graphs can be found in \cite{ChSh}.

\section{Conclusion}

In this letter, we addressed the question of physical manifestations of Vogel universality:
if it can be present in adjoint sector of generic Yang-Mills theories,
not just in the $3d$ Chern-Simons case, where it was originally discovered.
Significance of Vogel's construction is that certain physically relevant quantities
can depend on the gauge group through just a few parameters,
with no direct reference to somewhat complicated structure of root systems
and representation theory.
This seems to be in accordance with the spirit of various unification models,
from Grand Unification theories to strings, and deserves better examination and understanding.

In this letter, we claimed that at least the two-dimensional Yang-Mills theory
demonstrates the Vogel's universal behaviour:
at least, the first few coefficients of the large $\gamma$ expansion of the Wilson averages
in the adjoint and defining representations are universal functions $\eta_{i,j}(\A_1,\A_2)$ independent of the group,
i.e. dependence of the Wilson averages on the gauge group is completely given by the Vogel's parameters:
\be
\boxed{
W_{Adj/f}^G(C)=\sum_{i=0}(h^\vee)^{-i}\sum_{j=0}^i\eta_{i,j}(\A_1,\A_2)\cdot\beta^j
}
\ee
This result may seem not so surprising, because of the intimate relations
between 2d and 3d Yang-Mills theories, with the former lying at the
space-time boarder of the latter one and serving as the base for Hamiltonian approach to it.
Still,  there is no clear relation between the 2d and 3d Wilson averages,
thus the concrete result does not look well-anticipated.
Moreover, the situation is not entirely clear: certain properties, for instance, symmetry with respect to the triple of parameters $\alpha, \beta, \gamma$, while present in the three-dimensional case, are not simple to check in our two-dimensional considerations.

It is remarkable that there are indications for the Vogel's universality within the defining representation. This is certainly true to the leading order in the large $N$ limit, since, in this asymptotics, the Wilson average in the adjoint representation is equal to the square of the corresponding value in the defining representation; in Chern–Simons theory, this corresponds to equality of the adjoint special knot polynomial and the square of that for the defining representation (\ref{sp}), \cite{MMMuniv,BM4}. However, apart from the special polynomials, this assertion appears unusual (although Chern–Simons theory also contained certain hints of a kind of universality within the defining representation \cite{Isaev}).

It is important since one could expect that distinguishing of adjoint sector in the Vogel's universality could be related to its special role in physics, where confinement of heavy quarks in fundamental representations is changed for simple screening in the adjoint case.
As we saw in sec.5,  it seems that this argument does not really work in two-dimensional Yang-Mills theory: the asymptotics of Wilson averages is equally universal for the both kinds of representations.  Perhaps this is not so surprising, because the physical difference  is assumed to literally work only in higher dimensions, where there are dynamical degrees of freedom, while the two-dimensional Yang-Mills theory is topological.  Still, the fundamental universality is puzzling, because of already mentioned relation between $2d$ Yang-Mills theory and topological $3d$ Chern-Simons theory, where universality is usually restricted to the adjoint sector. This issue poses a question that deserves attention and new insights.

It would be of interest to investigate other Wilson averages within various regimes of $2d$ theory,
and also to examine whether the Vogel’s universality manifests itself in other dimensions.
In fact, even in the case of two-dimensional Yang–Mills theory, there is a lack of analytical results,
which hinders further progress; therefore, obtaining new analytical formulas would be highly beneficial.

\section*{Acknowledgements}

This work is supported by RSF grant 26-12-00191.


\begin{thebibliography}{99}

\bibitem{Vogel95} P. Vogel, {\sl Algebraic structures on modules of diagrams}, Preprint (1995), available at \url{https://webusers.imj-prg.fr/~pierre.vogel/diagrams.pdf}, J. Pure Appl. Algebra, {\bf 215} (2011) 1292-1339

\bibitem{Vogel99}  P. Vogel, {\sl The Universal Lie algebra}, Preprint (1999), available at \url{https://webusers.imj-prg.fr/~pierre.vogel/grenoble-99b.pdf}


\bibitem{KMS} D.~Khudoteplov, A.~Morozov, A.~Sleptsov,
Phys.Lett.B 867 (2025) 139586, arXiv:2503.13437

\bibitem{MS} A.Morozov and A.Sleptsov,
Eur.Phys.J.C 85 (2025) 1233, arXiv:2506.15280

\bibitem{MkrtVes12} R.L. Mkrtchyan, A.P. Veselov, 
JHEP {\bf 08} (2012) 153, arXiv:1203.0766

\bibitem{Mkrt13} R.L. Mkrtchyan, 
JHEP {\bf 09} (2013) 54, arXiv:1302.1507

\bibitem{KreflMkrt} D. Krefl, R. Mkrtchyan, 
JHEP {\bf 10} (2015) 45, arXiv:1506.03907

\bibitem{M2} R.L.~Mkrtchyan,
J. Geom. Phys. \textbf{129} (2018) 186-191,
arXiv:1709.03261

\bibitem{Westbury03} B. Westbury, 
Proceedings of the Tenth Oporto Meeting on Geometry, Topology and Physics, {\bf 18} (2001) suppl. 2003, pp. 49-82


\bibitem{MkrtQDims} R.L. Mkrtchyan, 
Nucl. Phys. {\bf B921} (2017) 236-249, arXiv:1610.09910

\bibitem{LandMan06} J.M. Landsberg, L. Manivel, 
Adv. Math. {\bf 201} (2006) 379-407

\bibitem{MkrtSergVes} R.L. Mkrtchyan, A.N. Sergeev, A.P. Veselov, 
J. Math. Phys. {\bf 53} (2012) 102106, arXiv:1105.0115

\bibitem{ManeIsaevKrivMkrt} M.Y. Avetisyan, A.P. Isaev, S.O. Krivonos, R.L. Mkrtchyan, 
Russian Journal of Mathematical Physics, {\bf 31} (2024) 379-388, arXiv:2311.05358

\bibitem{IsaevProv} A.P. Isaev, A.A. Provorov, 
Theor.Math.Phys. {\bf 206} (2021) 3-22, arXiv:2012.00746

\bibitem{IsaevKriv} A.P. Isaev, S.O. Krivonos, 
 J. Math. Phys. {\bf 62} (2021) 083503, arXiv:2102.08258

\bibitem{IsaevKrivProv} A.P. Isaev, S.O. Krivonos, A.A. Provorov, 
    Int. J. Mod. Phys. {\bf A38} (2023) 235003, arXiv:2212.14761

\bibitem{KhM} H.M.~Khudaverdian, R.L.~Mkrtchyan,
Lett. Math. Phys. \textbf{107} (2017) 1491-1514,
arXiv:1602.00337

    \bibitem{MMMuniv} A. Mironov, R. Mkrtchyan, A. Morozov, 
    JHEP {\bf 02} (2016) 078, arXiv:1510.05884

\bibitem{MMuniv} A. Mironov, A. Morozov, 
Phys. Lett. {\bf B755} (2016) 47-57, arXiv:1511.09077

\bibitem{BM4} L. Bishler, A. Mironov,
Eur. Phys. J. \textbf{C85} (2025) 911, arXiv:2506.06219

    \bibitem{KLS} D.~Khudoteplov, E.~Lanina, A.~Sleptsov,
{\sl Construction of Lie algebra weight system kernel via Vogel algebra},
arXiv:2411.14417

\bibitem{BM} L. Bishler, A. Mironov, 
Phys.Lett. {\bf B867} (2025) 139596, arXiv:2504.13831

\bibitem{B} L.~Bishler,
Nucl. Phys. \textbf{B1018} (2025) 117085,
arXiv:2507.11414

\bibitem{BMM} L. Bishler, A. Mironov, A. Morozov,
Phys. Lett. \textbf{B868} (2025) 139695, arXiv:2505.16569

\bibitem{MM} A.~Mironov, R.~Mkrtchyan,
{\sl A note on universality in refined Chern-Simons theory},
arXiv:2605.12469

\bibitem{Mig1} A.A.~Migdal,
Sov. Phys. JETP \textbf{42} (1975) 413-418

\bibitem{Mig2} A.A.~Migdal,
Sov. Phys. JETP \textbf{42} (1975) 743-746

\bibitem{Rus} B.E.~Rusakov,
Mod. Phys. Lett. \textbf{A5} (1990) 693-703

\bibitem{Vafa} M.~Aganagic, H.~Ooguri, N.~Saulina, C.~Vafa,
Nucl. Phys. \textbf{B715} (2005) 304-348,
hep-th/0411280

\bibitem{GRRY} A.~Gadde, L.~Rastelli, S.S.~Razamat, W.~Yan,
Phys. Rev. Lett. \textbf{106} (2011) 241602,
arXiv:1104.3850;
Commun. Math. Phys. \textbf{319} (2013) 147-193,
arXiv:1110.3740

\bibitem{CNS} M.J.~Crescimanno, S.G.~Naculich, H.J.~Schnitzer,
Nucl. Phys. \textbf{B446} (1995) 3-15,
hep-th/9503020

\bibitem{ChSh} M. Chepurnoi, M. Sharov, {\sl Wilson Loops in Two-Dimensional Yang–Mills Theory:
Representation Sums, Large-Rank Saddles,
and Vogel's Coordinates}, to appear

\bibitem{DZ} J.M.~Drouffe, J.B.~Zuber,
Phys. Rept. \textbf{102} (1983) 1

\bibitem{GKMU} A.~Mironov, A.~Morozov, G.W.~Semenoff,
Int. J. Mod. Phys. \textbf{A11} (1996) 5031-5080, arXiv:hep-th/9404005

\bibitem{MMZU} A.~Mironov, A.~Morozov, Z.~Zakirova,
Phys. Lett. \textbf{B831} (2022) 137178,
arXiv:2203.03869

\bibitem{Mac} I.G. Macdonald, {\it Symmetric functions and Hall polynomials},   Oxford University Press, 1995

\bibitem{DK} M.R.~Douglas, V.A.~Kazakov,
Phys. Lett. \textbf{B319} (1993) 219-230,
hep-th/9305047

\bibitem{Bu} D.V.~Boulatov,
Mod. Phys. Lett. \textbf{A9} (1994) 365-374,
hep-th/9310041

\bibitem{DaK} J.M.~Daul, V.A.~Kazakov,
Phys. Lett. \textbf{B335} (1994) 371-376,
hep-th/9310165

\bibitem{GM} D.J.~Gross, A.~Matytsin,
Nucl. Phys. \textbf{B429} (1994) 50-74,
hep-th/9404004

\bibitem{CS} M.J.~Crescimanno, H.J.~Schnitzer,
Int. J. Mod. Phys. \textbf{A11} (1996) 1733-1746,
hep-th/9501099

\bibitem{CNS2} M.J.~Crescimanno, S.G.~Naculich, H.~J.~Schnitzer,
Phys.Rev. {\bf D54} (1996) 1809-1813, hep-th/9601104

\bibitem{Isaev} A.P.~Isaev,
{\sl Vogel universality and beyond},
arXiv:2601.01612

\end{thebibliography}
\end{document}